\documentclass[aps,twocolumn,prb,floatfix,superscriptaddress,showpacs,footinbib]{revtex4-2}
\usepackage[T1]{fontenc}        
\usepackage[english]{babel}     
\usepackage{microtype}          

\usepackage{amssymb}

\usepackage{graphicx}
\usepackage{amsmath,bm}
\usepackage{blindtext}
\usepackage{xcolor}
\usepackage{hyperref}
\hypersetup{
	colorlinks,%
	citecolor=blue,%
	linkcolor=blue,%
	urlcolor=blue}
 
\usepackage{booktabs}
 
\usepackage{xcolor}
\usepackage{verbatim}
\usepackage{float}
\usepackage{silence}
\newcommand{\avg}[1]{\langle#1\rangle}
\newcommand{\ket}[1]{|#1\rangle}
\newcommand{\bra}[1]{\langle#1|}

\newcommand{\XiD}{\Xi_{\text{d}}}
\newcommand{\XiA}{\Xi_{\text{AM}}}

\newcommand{\aR}{\alpha_{\text{R}}}
\newcommand{\JAM}{J_{\text{AM}}}

\newcommand{\Eso}{E_{\text{so}}}
\newcommand{\Ds}{\Delta_{s}}

\usepackage{lipsum}
\begin{document}
	
\title{All-electrical spin relaxation in $d$-wave altermagnet quantum dot}%

\author{G. S. Diniz}
\affiliation{Instituto de F\'isica, Universidade Federal de Catal\~ao, Catal\~ao, GO 75705-220, Brazil.}
\email{ginetom@gmail.com}
\author{E. Vernek}
\affiliation{Instituto de F\'isica, Universidade Federal de Uberl\^andia, Uberl\^andia, Minas Gerais 38400-902, Brazil}
\email{vernek@ufu.br}

\date{\today}%

\begin{abstract}
We investigate spin relaxation in a gate-defined quantum dot hosted in an
altermagnet. We consider a minimal model of a $d$-wave altermagnet on a Lieb
lattice. The electrically gate-defined quantum dot induces a parabolic potential whose widths control the confinement lengths along the principal axes. By assuming different confinement lengths along the x and y directions, we obtain an elliptical quantum dot with broken $C_{4z}\mathcal{T}$ symmetry. This enables spin splitting of the energy doublets for specific orientations of the dot. Focusing on the ground-state doublet, we evaluate the spin relaxation rates (for deformation potential and bond length change) and demonstrate that fine control can be achieved in altermagnets by tuning the electrical gate confinement (along the $x$- and $y$-directions) and the dot orientation, without requiring an external magnetic field.
\end{abstract}
 
\maketitle
 

\section{Introduction}
\label{introduction}
The relaxation of an electron spin is a central figure of merit for any spin-based qubit. A spin confined in a semiconductor quantum dot is a natural two-level system~\cite{Loss1998}, and its usefulness for quantum information depends on how the lifetimes of its state, the relaxation time $T_1$ and the decoherence time $T_2\le2T_1$, compare with the duration of logical operations~\cite{DiVincenzo2000,Hanson2007,Kloeffel2013,Burkard2023}. Understanding which mechanisms determine $T_1$, and how they depend on materials and confinements, therefore, decides whether a given platform can host a qubit and which sources of decoherence must be controlled~\cite{Zutic2004,Hanson2007}. The first and most complete picture was obtained for quantum dots in GaAs and related III--V semiconductors. There, the spin--orbit interaction admixes states of opposite spin, so that acoustic phonons can induce spin-flips. The resulting rates and their dependence on the magnetic field, the spin--orbit coupling, and the shape of the dot were worked out
theoretically~\cite{Khaetskii2000,Khaetskii2001,Golovach2004,Bulaev2005,Stano2006,Olendski2007} and confirmed experimentally, with spin lifetimes from milliseconds to more than one
second~\cite{Elzerman2004,Kroutvar2004,Amasha2008}. Two-dimensional materials later emerged as alternatives to GaAs. Examples include graphene, whose weak spin--orbit coupling and low density of nuclear spins promise long coherence times~\cite{Trauzettel2007,PhysRevB.82.125401}, graphene nanoribbons~\cite{Droth2011,PhysRevB.87.205432}, bilayer graphene, whose gate-defined dots have shown spin relaxation times from hundreds of microseconds to tens of milliseconds~\cite{Banszerus2022,Gachter2022} that have recently been analyzed theoretically~\cite{j6cp-6m5j}, and transition-metal dichalcogenides~\cite{Kormanyos2014}.

Recently, a distinct magnetic phase, altermagnetism, has attracted considerable attention. In an altermagnet the magnetic order is collinear and fully compensated, as in an antiferromagnet, but the two sub-lattices of opposite spin are related by a crystal rotation or mirror rather than by a translation or inversion. As a result, time-reversal symmetry is broken and the bands are spin split even without spin--orbit coupling, with a momentum dependence of even ($d$-, $g$- or $i$-wave) symmetry~\cite{Hayami2019,Yuan2020,Smejkal2020,PhysRevX.12.031042,PhysRevX.12.040501}.
This combination of a large, non-relativistic spin splitting with a vanishing net magnetization makes altermagnets an attractive platform for new physical phenomena and for spintronic applications, such as efficient spin splitters and giant tunneling magnetoresistance without stray fields~\cite{GonzalezHernandez2021,Smejkal2022c,Bai2024,Song2025}. Experimentally, altermagnetism has been reported in materials with different crystal structures and different symmetries of the spin splitting: the $g$-wave altermagnets MnTe~\cite{Krempasky2024,Lee2024} and CrSb~\cite{Reimers2024}, the $d$-wave candidate Mn$_5$Si$_3$~\cite{Reichlova2024}, RuO$_2$, whose magnetic ground state is still debated~\cite{Fedchenko2024,Hiraishi2024}, and the layered metallic
$d$-wave altermagnets KV$_2$Se$_2$O~\cite{Jiang2025} and Rb$_{1-\delta}$V$_2$Te$_2$O~\cite{Zhang2025}, members of the V$_2X_2$O family whose monolayers were predicted to host crystal-symmetry-paired
spin--valley locking~\cite{Ma2021}.

Despite the importance of spin relaxation for spintronic and quantum devices, only a few works have addressed it in altermagnets, all of them in extended systems, where the momentum-dependent spin splitting acts as a D'yakonov--Perel' field. Denisov and \v{Z}uti\'c showed that a $d$-wave spin splitting leads to strongly anisotropic spin dynamics~\cite{Denisov2024}, Sun \emph{et al.} studied spin relaxation and transport in $d$-wave altermagnets with kinetic spin Bloch equations~\cite{v12v-gl4n}, and Liu \emph{et al.} derived the spin-relaxation-time tensor of two-dimensional $X$-wave magnets with Rashba spin--orbit coupling, covering the $d$-, $g$- and $i$-wave
altermagnets as well as $p$- and $f$-wave magnets~\cite{k8v2-h3dy}. At the same time, gate-defined quantum dots in $d$-wave altermagnets have just been proposed as field-free spin qubits: an elliptic confinement turns the momentum-dependent spin splitting into a qubit splitting set by the shape of the dot~\cite{vakili,abadillo}. These proposals estimate $T_1$ from fluctuations of the N\'eel vector~\cite{abadillo} and, in an in-plane magnetic field, from a strain coupling to acoustic phonons~\cite{vakili}. In this work we study the phonon-induced spin relaxation of such a qubit at an all-electrical setup. We consider a minimal model of a two-dimensional $d$-wave altermagnet with Rashba spin--orbit coupling, in which electrical gates define a dot with different confinement lengths along two perpendicular axes. In a circular dot the combined symmetry $C_{4z}\mathcal{T}$ of a fourfold rotation and time reversal keeps every level twofold degenerate, although time-reversal alone is broken. An elliptic confinement breaks $C_{4z}$, and with it $C_{4z}\mathcal{T}$, and lifts the degeneracy of the ground state doublet without any magnetic field, provided the axes of the dot do not lie along the nodal directions of the $d$-wave splitting. The Rashba coupling mixes its two spin components and thereby opens a channel for its relaxation by the emission of acoustic phonons, through both the deformation potential and the strain-induced change of the altermagnetic exchange.

By combining analytical and numerical calculations, we explored the lifted degeneracy of the ground doublet within the minimal $d$-wave altermagnet model, and calculated the spin relaxation rates for both the bond length change (BLC) and deformation potential (DP) mechanisms. We used relevant theoretical and experimental parameters to obtain the most reliable results. The relaxation rates were calculated using Fermi's golden rule, considering the emission of both longitudinal and transverse acoustic phonons, followed by a discussion of the relevance of each channel on the rates.

The paper is organized as follows. In Sec.~\ref{model} we present the model and formalism considered to address the problem, while in Sec.~\ref{results} the results are displayed and the related discussion is performed. The final remarks are given in Sec.~\ref{summary}.

\section{Model and Formalism}
\label{model}
\subsection{The bulk $d$-altermagnet with Rashba SOC}
\begin{figure}[h!]
\includegraphics[scale=0.27]{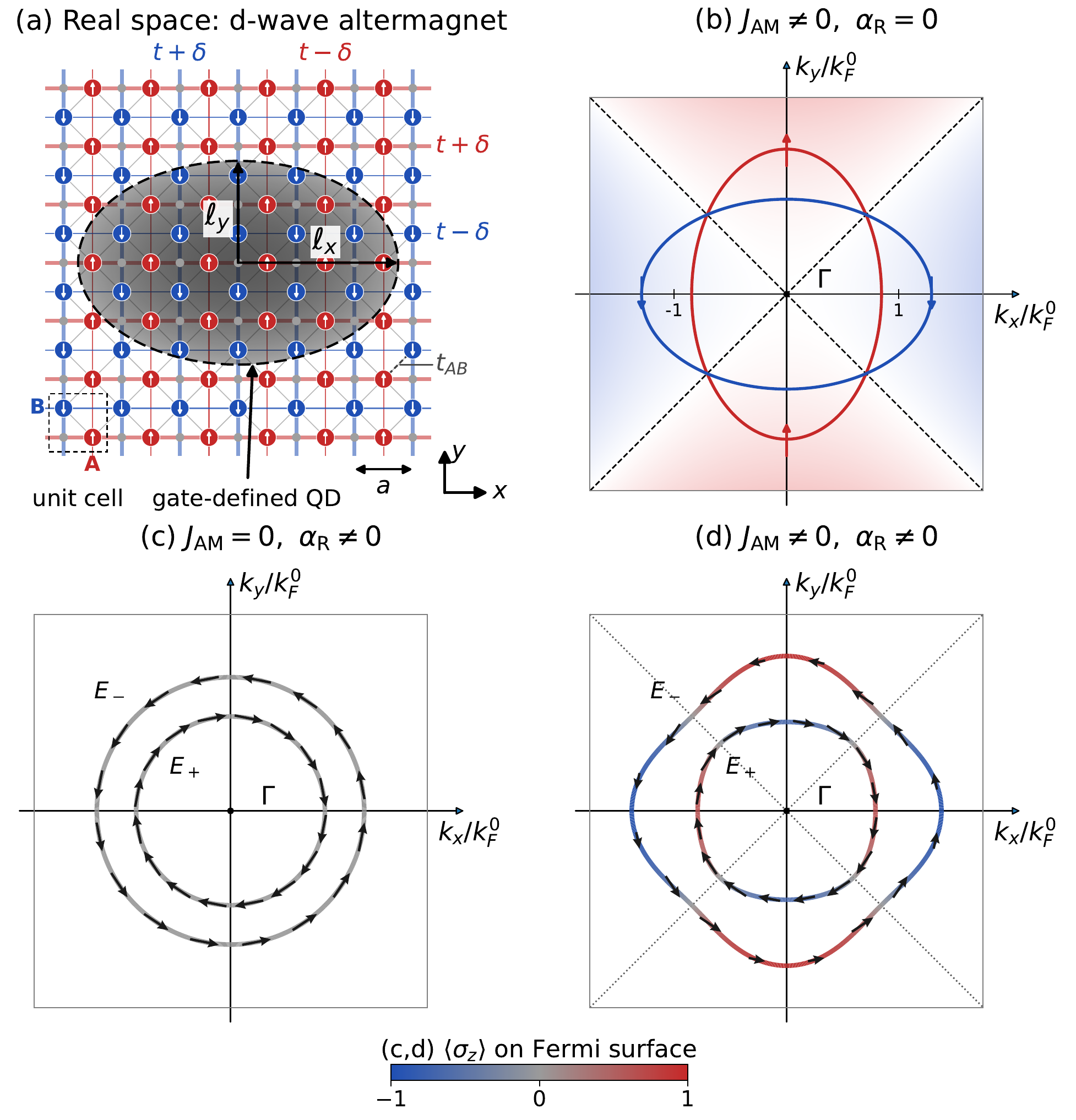}
\caption{(a) Real-space lattice of the minimal $d$-wave altermagnet: the dashed square representing the unit cell with hopping parameters $t_{x/y}=t\pm\sigma\delta$ ($\sigma=\pm1$ and $\delta$ is the anisotropy), and $t_{AB}$ connecting the $A$-$B$ sites \cite{PhysRevB.110.144412,PhysRevLett.134.096703}.
(b)--(d) Fermi surfaces of Eq.~\eqref{Hk} drawn at $E=E_F$, with momenta in units of
$k_F^0=\sqrt{2m^*E_F}/\hbar$.
(b) $J_{\text{AM}}= 0.4\,\hbar^2/2m^*$, $\alpha_{\text{R}}=0$: spin-$\uparrow$ (red) and
spin-$\downarrow$ (blue) Fermi surfaces. The background shading is
$\Delta E=E_\uparrow-E_\downarrow$, and the dashed lines are the nodal lines $k_x=\pm k_y$.
(c) $J_{\text{AM}}=0$, $\alpha_{\text{R}}=0.35\,E_F/k_F^0$: pure Rashba case.
(d) $J_{\text{AM}}= 0.4\,\hbar^2/2m^*$, $\alpha_{\text{R}}=0.35\,E_F/k_F^0$.
In (c) and (d), the color along each contour gives $\langle\sigma_z\rangle$ and the arrows
give the in-plane spin $(\langle\sigma_x\rangle,\langle\sigma_y\rangle)$ of the bands $E_\pm(k)$. 
The shaded ellipse in (a) represents the schematic of a gate-defined elliptic quantum dot with semi-axes $\ell_x$ and $\ell_y$. Notice that in this schematic representation, the Rashba term has no counterpart in this lattice.}
\label{fig1}
\end{figure}

We consider a two-dimensional electron gas (2DEG) subjected to an intrinsic $d$-wave altermagnetic exchange field and a Rashba spin-orbit coupling (RSOC). Fig.~\ref{fig1}(a) shows a minimal lattice realization of the altermagnetic exchange field, for a $d$-wave altermagnet with $P4/mmm$ symmetry, defined on a Lieb-type lattice \cite{PhysRevB.110.144412,PhysRevLett.134.096703}. This system features an unconventional non-relativistic spin-momentum locking that fundamentally breaks time-reversal symmetry while maintaining zero net macroscopic magnetization \cite{PhysRevX.12.031042,PhysRevX.12.040501}. 

The total effective continuous Hamiltonian $H(\mathbf{k})$ for the electron states in momentum space is constructed by summing the individual contributions, $H(\mathbf{k}) = H_{0} + H_{\text{AM}} + H_{\text{RSOC}}$, where $\mathbf{k} = (k_x, k_y)$ is the two-dimensional wave vector \cite{PhysRevB.108.054511,PhysRevB.110.054427}. The model is formulated in the two-level spin basis defined by $\Psi_{\mathbf{k}} = (\psi_{\mathbf{k}\uparrow}, \psi_{\mathbf{k}\downarrow})^T$. 
The non-interacting continuous kinetic part of the 2DEG is described by an isotropic free-electron dispersion characterized by an effective mass $m^*$. The corresponding $H_{0}$ term is given by:
\begin{equation}
H_{0} = \frac{\hbar^2 k^2}{2m^*} \sigma_0 = \frac{\hbar^2 (k_x^2 + k_y^2)}{2m^*} \sigma_0,
\end{equation}
where $\sigma_0$ is the $2 \times 2$ identity matrix. For a $d$-wave altermagnet characterized by a $d_{x^2-y^2}$ orbital symmetry and an out-of-plane N\'eel vector oriented along the $z$-axis ($\hat{\mathbf{n}} = \hat{\mathbf{z}}$), the exchange splitting has a momentum dependence proportional to $k_x^2 - k_y^2$. Consequently, the exchange field couples the momentum exclusively to the out-of-plane Pauli spin matrix $\sigma_z$,
\begin{equation}
H_{\text{AM}} = J_{\text{AM}} (k_x^2 - k_y^2) \sigma_z,
\end{equation}
where $J_{\text{AM}}$ represents the effective strength of the altermagnetic exchange interaction \cite{PhysRevX.12.031042}, where it is interesting to associate to the spin-dependent mass anisotropy \cite{mass-anisotropy}. Due to the structural inversion asymmetry (SIA) present in many 2D heterostructures, or by inversion asymmetry induced by a substrate or perpendicular electric field introduced by the gate, the electrons experience a Rashba spin-orbit coupling \cite{winkler2003spin}. This relativistic interaction results in a momentum-dependent \emph{effective magnetic field} locked in the 2D plane, which we add it at the level of the continuum model, given by,
\begin{equation}
H_{\text{R}} = \alpha_{\text{R}} (k_y \sigma_x - k_x \sigma_y).
\end{equation}
Here $\alpha_{\text{R}}$ is the Rashba coupling parameter, and $\sigma_x$, $\sigma_y$ are the in-plane Pauli matrices \cite{JETPL}. We can then rewrite $H(\mathbf{k})$ in the simplified form, written in the pseudovector basis, as
\begin{equation}
H(\bm{k}) = \epsilon_0(\bm{k}) \sigma_0 + \bm{d}(\bm{k}) \cdot \bm{\sigma},
\label{Hk}
\end{equation}
with $\epsilon_0(\bm{k})=\frac{\hbar^2k^2}{2m^*}$, and $\bm{d}(\bm{k}) = \Big(\alpha_{\text{R}} k_y, \; -\alpha_{\text{R}} k_x, \; J_{\text{AM}} (k_x^2 - k_y^2) \Big)$, 
where the magnitude of the effective field is $d(\bm{k}) \equiv |\bm{d}(\bm{k})| = \sqrt{\alpha_{\text{R}}^2 (k_x^2 + k_y^2) + J_{\text{AM}}^{2}(k_x^2 - k_y^2)^2}$.
The diagonalization of Eq.~\ref{Hk} is straightforward, and the corresponding eigenvalues are $E_{\pm}(\bm{k}) = \epsilon_0(\bm{k}) \pm d(\bm{k})$, from which we can use polar coordinates, $(k_x = k \cos\phi, \, k_y = k \sin\phi)$ or $k = \sqrt{k_x^2 + k_y^2}$, so we can write
\begin{equation}
E_{\pm}(k, \phi) = \epsilon_0(k) \pm \sqrt{(J_{\text{AM}} k^2\cos{2\phi})^2  + k^2\alpha_{\text{R}}^2}.
\end{equation}
To obtain the eigenstates, we can parametrize the effective Zeeman/SOC field $\bm{d}(\bm{k})$ in spherical coordinates, $\hat{\bm{d}}(\bm{k}) \equiv \frac{\bm{d}(\bm{k})}{d(\bm{k})} = (\sin\theta_{\bm{k}} \cos\varphi_{\bm{k}}, \sin\theta_{\bm{k}} \sin\varphi_{\bm{k}}, \cos\theta_{\bm{k}})^{T}$,
where the Bloch-sphere polar angle $\theta_{\bm{k}} \in [0, \pi]$ and azimuthal angle $\varphi_{\bm{k}} \in [0, 2\pi)$ are defined by
\begin{align}
\cos\theta_{\bm{k}} &= \frac{d_z(\bm{k})}{d(\bm{k})} = \frac{J_{\text{AM}} (k_x^2 - k_y^2) }{\sqrt{(J_{\text{AM}} k^2\cos{2\phi})^2  + k^2\alpha_{\text{R}}^2}}, \label{eq:cos_theta} \\
\sin\theta_{\bm{k}} &= \frac{\sqrt{d_x^2 + d_y^2}}{d(\bm{k})} = \frac{\alpha_{\text{R}} k}{d(\bm{k})}. \label{eq:sin_theta}
\end{align}
Recasting the polar coordinates for momentum, the in-plane components become, $d_x = \alpha_{\text{R}} k \sin\phi$ and $d_y = -\alpha_{\text{R}} k \cos\phi$. Thus, the azimuthal angle $\varphi_{\bm{k}}$ of the $\bm{d}$-vector is related to the momentum angle $\phi$ as
\begin{equation}
e^{i\varphi_{\bm{k}}} = \frac{d_x + i d_y}{\sqrt{d_x^2 + d_y^2}} = \sin\phi - i\cos\phi = -i e^{i\phi} = e^{i(\phi - \pi/2)}.
\end{equation}
In terms of these angles, the orthonormal eigenspinors take the standard form for the upper band ($E_+$) and lower band ($E_-$), given by $|\psi_+(\bm{k})\rangle = [\cos(\frac{\theta_{\bm{k}}}{2}), -i e^{i\phi} \sin\left(\frac{\theta_{\bm{k}}}{2}\right)]^{T}$ and 
$|\psi_-(\bm{k})\rangle = [-i e^{-i\phi} \sin\left(\frac{\theta_{\bm{k}}}{2}\right), \cos(\frac{\theta_{\bm{k}}}{2})]^{T}$, respectively,
%
%
%
which are orthonormal and carry spin $\avg{\bm\sigma}_\pm=\pm\hat{\bm d}(\bm k)$. In particular $\avg{\sigma_z}_\pm=\pm\cos\theta_{\bm k}$ changes sign between the $k_x$ and $k_y$ axes and vanishes on the diagonals. This is the $d$-wave altermagnetic spin texture~\cite{PhysRevX.12.031042,PhysRevX.12.040501}.

For $\alpha_{\text{R}}=0$ [Fig.~\ref{fig1}(b)], $\bm{d}(\bm{k})=J_{\text{AM}}(k_x^2-k_y^2)\hat{\bm{z}}$,
so $\sigma_z$ is conserved and
$E_s(\bm{k})=\hbar^2k^2/2m^*+sJ_{\text{AM}}(k_x^2-k_y^2)$ with $s=\pm1$.
The Fermi surfaces are ellipses with semi-axes
$k_F^0/\sqrt{1\pm J_{\text{AM}}/(\hbar^2/2m^*)}$, which remain closed only for
$|J_{\text{AM}}|<\hbar^2/2m^*$. For $J_{\text{AM}}>0$ the spin-$\uparrow$ surface is elongated along $k_y$ and the
spin-$\downarrow$ surface along $k_x$; a $90^\circ$ rotation maps one onto the other, reflecting the $[C_2\Vert C_{4z}]$ 
symmetry that relates sublattices A and B in Fig.~\ref{fig1}(a).
The spin splitting $\Delta E=2J_{\text{AM}}(k_x^2-k_y^2)$ has $d_{x^2-y^2}$ symmetry: it changes
sign between the $k_x$ and $k_y$ axes and vanishes on the nodal lines $k_x=\pm k_y$, where the two
Fermi surfaces cross. Reversing the sign of $J_{\text{AM}}$ interchanges the
roles of $\uparrow$ and $\downarrow$, equivalent to a $90^\circ$ rotation of the Fermi surfaces.

For $J_{\text{AM}}=0$ [Fig.~\ref{fig1}(c)], Eq.~\eqref{Hk} reduces to the Rashba
model, with $\bm{d}(\bm{k})=\alpha_{\text{R}}(k_y,-k_x,0)$ and isotropic bands
$E_\pm(k)=\hbar^2k^2/2m^*\pm\alpha_{\text{R}}k$. The Fermi surfaces are two concentric circles
with radii $k_\pm=\mp m^*\alpha_{\text{R}}/\hbar^2+\sqrt{(m^*\alpha_{\text{R}}/\hbar^2)^2+(k_F^0)^2}$,
so the inner one belongs to $E_+$. The spin is locked perpendicular to the momentum,
$\langle\bm{\sigma}\rangle_\pm=\pm(\sin\theta,-\cos\theta,0)$ with
$\bm{k}=k(\cos\theta,\sin\theta)$. It lies entirely in plane ($\langle\sigma_z\rangle=0$) and has opposite helicity on the two bands. Unlike panel (b), the spin splitting $2\alpha_{\text{R}}k$ is isotropic, there are no nodal lines, and the only band degeneracy is at $\Gamma$.

When both RSOC and altermagnetic terms are present [Fig.~\ref{fig1}(d)], spin is not a conserved quantity and the eigenstates are the bands $E_\pm(\bm{k})=\epsilon_0(\bm{k})\pm d(\bm{k})$, with spin expectation
value $\langle\bm{\sigma}\rangle_\pm=\pm\bm{d}(\bm{k})/d(\bm{k})$. The two terms compete
anisotropically. Along the $k_x$ and $k_y$ axes the altermagnetic term dominates and the
out-of-plane component $\langle\sigma_z\rangle_\pm=\pm J_{\text{AM}}(k_x^2-k_y^2)/d(\bm{k})$
(color scale) approaches the values of panel (b). Along the diagonals $k_x=\pm k_y$, $d_z=0$ and
the spins are fully in plane, as in panel (c). The Rashba term removes the nodal lines of
panel (b): the bands are split there by $2\alpha_{\text{R}}k$, the Fermi surfaces no longer
cross, and $E_+$ and $E_-$ become degenerate only at $\Gamma$. Panel (d) therefore interpolates
continuously between panel (b) ($\alpha_{\text{R}}\to0$) and panel (c) ($J_{\text{AM}}\to0$).
Reversing the sign of $J_{\text{AM}}$ leaves the shapes of $E_\pm$ and the in-plane helicities
unchanged but reverses $\langle\sigma_z\rangle$ on both bands. For $J_{\text{AM}}>0$, the $E_+$ band is spin-$\uparrow$-polarized ($\langle\sigma_z\rangle>0$)
along $k_x$ and spin-$\downarrow$-polarized along $k_y$, and the reverse holds for $E_-$.

\subsection{The gate defined elliptic quantum dot}
To allow for analytical solution and comparison to previous studied systems (for specific conditions), we choose to define the quantum dot in a parabolic potential. This also avoids complexities associated to inter-channel hybridization imposed by the altermagnet and RSOC in finite potentials requiring sophisticated schemes to solve it. As we are interested in the calculation of spin-relaxation of the two lowest energy states (ground state doublet), for circular dots this can not be achieved: the presence of altermagnet and RSOC, the symmetry $C_{4z}\mathcal{T}$ is preserved, hence, every level is forced to be exactly twofold degenerate (there is no spin-splitting of the ground state) \cite{abadillo}. To circumvent this, we can assume a distorted circular dot, i.e. an ellipse, as represented by the elliptic QD shown in Fig. \ref{fig1}(a), which has semi-axis $\ell_{x}$ and $\ell_{y}$. By using this assumption, depending on the orientation of the dot axis, we can break the $C_{4z}\mathcal{T}$ symmetry, and therefore obtain a spin-splitting of the ground state. Therefore, within this aforementioned argument, let us assume the following addition of the parabolic potential, $V(X,Y)$ to Eq.~\ref{Hk},
\begin{equation}
H_{dot}(\bm{k}) = \epsilon_0(\bm{k}) \sigma_0 + \bm{d}(\bm{k}) \cdot \bm{\sigma} + V(X,Y),
\label{Hdot}
\end{equation}
where the harmonic confinement parabolic potential, $V=\tfrac12m^*(\omega_x^2X^2+\omega_y^2Y^2)$ 
defines the elliptic quantum dot \cite{vakili,abadillo} with the semi-axes $\ell_{x,y}$ corresponding to the confinement lengths $\ell_{x,y}=\sqrt{\hbar/m^*\omega_{x,y}}\gg a$ ($a$ is the lattice constant), as schematically shown by the shaded area in Fig.~\ref{fig1}(a). We assumed the principal axes $(X,Y)$ (dot frame) to be generically rotated by an angle $\beta$ with respect to the crystal axes $(x,y)$, satisfying $X=x\cos\beta+y\sin\beta$ and $Y=-x\sin\beta+y\cos\beta$. Experimentally, lithography can define the orientation of the QDs, while the gate voltages can be used to set $\hbar\omega_{x}$ and $\hbar\omega_{y}$, hence the size and aspect ratio of the dot. Also, a top or back gate can be used to tune $\alpha_R$ through the perpendicular electric field \cite{PhysRevLett.78.1335}.

\begin{figure}[!htb]
\centering
\includegraphics[scale=0.50]{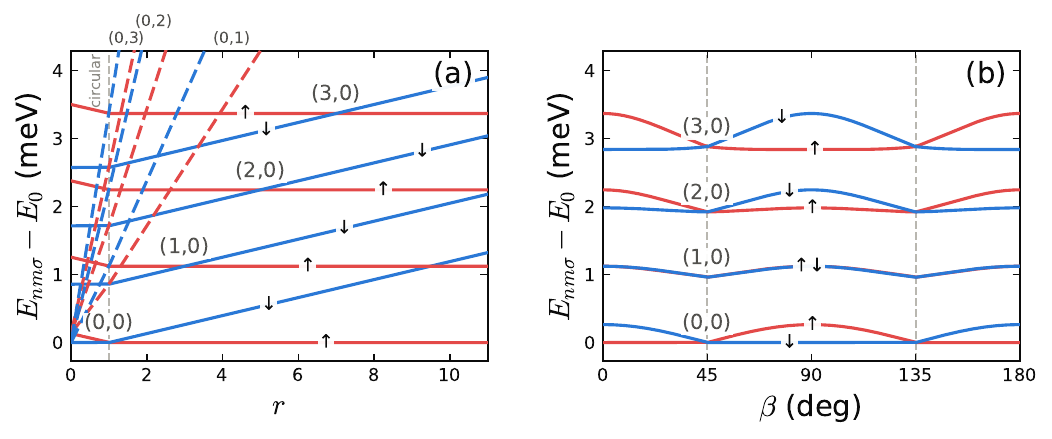}
\caption{Lowest $E_{nm}$ doublets, written $(n,m)$ in the figure for simplification, of the elliptic dot without RSOC ($\alpha_R=0$), from the analytical spectrum, Eq.~\eqref{eq:exact}. Energies are measured from the ground state $E_0$. Red (blue) lines are spin~$\uparrow$ ($\downarrow$). Solid lines (Dashed lines) are the $(n,0)$, $(0,m)$ doublets of $E_{nm\sigma}$, respectively for the n(m) range of $0$--$3$. (a)~Dependence on the confinement ratio $r=\hbar\omega_y/\hbar\omega_x$ (with fixed $\hbar\omega_x=1$~meV and $\beta=0$) \cite{ratio}. The $(n,0)$ doublets are degenerate at $r=2n+1$. The $(0,m)$ doublets are degenerate at $1/(2m+1)$, inside the narrow region $\hbar\omega_y<\hbar\omega_x$ where they are the lowest excitations. The ground doublet is degenerate at the circular point, where the ground-state spin reverses. Dashed vertical lines mark the circular dot. (b)~Dependence on the orientation $\beta$ of the dot axes at $r=3$. Every doublet is degenerate at $\beta=45^\circ$ and $135^\circ$, where the ground-state spin reverses. At this aspect ratio the $(1,0)$ doublet is also accidentally degenerate at $\beta=0^\circ$, $90^\circ$ and $180^\circ$. Here, we adopt $E_{0}$ = min$(E_{00\uparrow} , E_{00\downarrow})$ and the parameters are $m^*=0.1\,m_0$, $J_{AM}=100$~meV\,nm$^2$ ($\zeta=0.26$).}
\label{fig2}
\end{figure}

The QD problem can be analytically evaluated for $\alpha_{R}=0$, as the problem can be mapped to a 2D harmonic oscillator (see App.~\ref{App-B} for details). Figure~\ref{fig2} shows how the spin-split orbital doublets depend on the shape (electrical gate) and orientation in the absence of RSOC. For $\alpha_R$=0, $\sigma_z$ is a good quantum number and the spectrum is given analytically (see App.~\ref*{App-B}). In Fig.~\ref{fig2}(a) (fixed $\hbar\omega_x=1$~meV and $\beta=0$), $r=\hbar\omega_y/\hbar\omega_x>$1 elongates the dot along $x$. The spin-$\uparrow$ state of each $E_{n0}$ doublet stays at a fixed energy $n\hbar\omega_x\sqrt{1+\zeta}$ above the ground state (where $\zeta=2m^*J_{AM}/\hbar^2$ represents the altermagnet anisotropy with effective mass $m^*$, see App.~\ref{App-A}), while the spin-$\downarrow$ rises linearly, following $E_{n0\downarrow}-E_0=n\hbar\omega_x\sqrt{1-\zeta}+\tfrac12(\hbar\omega_y-\hbar\omega_x)f(\zeta)$, with $f(\zeta)=\sqrt{1+\zeta}-\sqrt{1-\zeta}\,=\zeta+\frac{\zeta^3}{8}+\dots$ \cite{abadillo}. The two states cross at $r=2n+1$, where the extra kinetic energy of the $n$ quanta along $x$ exactly compensates the zero-point imbalance that splits the ground doublet. Below $r=1$ the roles of the two axes are exchanged. The dot is elongated along $y$, the ground state is spin~$\downarrow$, and the lowest excitations are the $E_{0m}$ doublets, which are degenerate at $r=1/(2m+1)$. The two halves of the panel are related exactly. With $r$~\cite{ratio} and $\hbar\omega_x$ fixed, we get $E_{nm\sigma}(r)=r\,E_{mn,-\sigma}(1/r)$. This follows from interchanging $x$ and $y$, which reverses the sign of the altermagnetic term and must therefore be accompanied by $\sigma\to-\sigma$ (the $C_{4z}\mathcal T$). The splitting of the ground doublet grows with the anisotropy on both sides, up to specific value of $\hbar\omega_y<\hbar\omega_x$, where a level of the (0,1) doublet drops below the upper level of the ground doublet. Fig.~\ref{fig2}(b) shows the effect of rotating an elliptic dot with $r=3$ away from the crystal axes. To leading order, every doublet splitting is modulated as $\cos2\beta$. All doublets become degenerate at $\beta=45^\circ$ and $135^\circ$, where the dot axes are aligned with the nodal directions of the altermagnet, and the ground-state spin reverses there. At this particular aspect ratio the $(1,0)$ doublet is already accidentally degenerate at $\beta=0$, because $\tfrac12\hbar\omega_y=\tfrac32\hbar\omega_x$ [see Eq.~\eqref{eq:nmsplit}].

\begin{figure}[!htb]
\centering
\includegraphics[width=\linewidth]{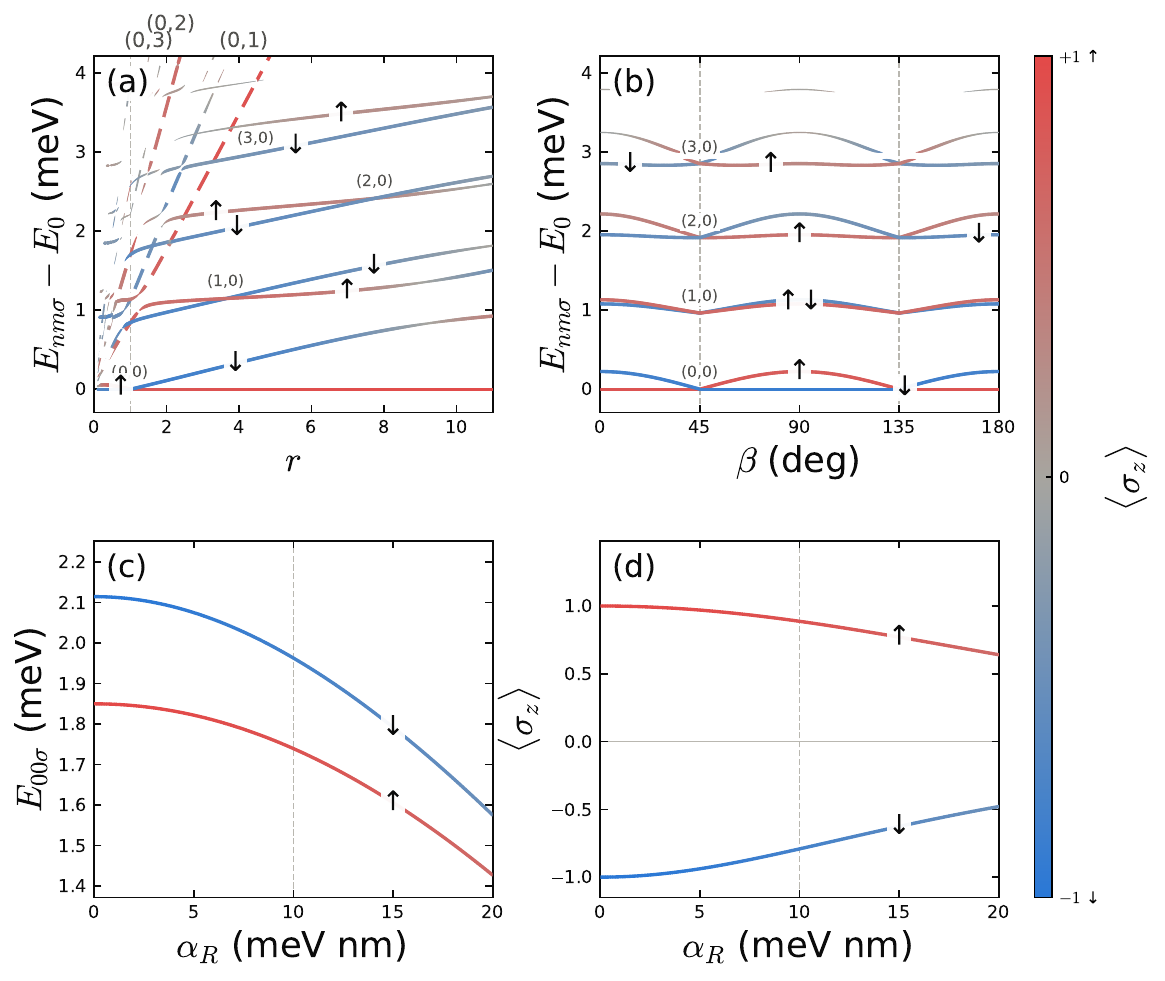}
\caption{Elliptic dot with Rashba coupling, from exact numerical diagonalization (other parameters as in Fig.~\ref{fig2}). Line color is the $\avg{\sigma_z}$ of each level (colour bar).
(a),~(b)~Levels for $\alpha_R=10$~meV\,nm, measured from the ground state $E_0$. Each level is drawn with a width proportional to its largest overlap $|\langle n,m,\sigma|\psi\rangle|^2$ with one of the plotted $\alpha_R=0$ doublet states: full width above $0.6$, nothing below $0.3$. A doublet state that Rashba coupling spreads over two levels therefore appears as two thinner lines. Solid lines are the $(n,0)$ doublets ($n=0$--$3$), with arrows representing the spin $\sigma$ for $\alpha_R=0$ state. Dashed lines are the $(0,m)$ doublets ($m=1$--$3$). (a) $E_{nm\sigma}$ vs. $r$ at $\hbar\omega_x=1$~meV and $\beta=0$. The two members of each doublet lie in opposite $C_{2z}$ allowing them to \emph{cross}. For $(0,0)$ (the ground state doublet) the crossing stays at the circular point (gray vertical dashed line), fixed by $C_{4z}\mathcal T$. (b)$E_{nm\sigma}$ vs. $\beta$ at $r=3$. All doublets stay exactly degenerate at $45^\circ$ and $135^\circ$. (c)~The $(0,0)$ doublet versus $\alpha_R$ from $0$ to $20$~meV\,nm, for the elliptic QD of panel (b) at $\beta=0$ ($\hbar\omega_x=1$~meV, $\hbar\omega_y=3$~meV), and (d) their $\avg{\sigma_z}$. The two members are the lowest levels of the two $C_{2z}$ sectors for every $\alpha_R$. The vertical line marks the $\alpha_R=10$~meV\,nm in panels (c) and (d).}
\label{fig3}
\end{figure}

For $\alpha_{R} \neq 0$, $\sigma_z$ is no longer conserved. We calculate its dependence by exact diagonalization considering the effect of both the altermagnet and the RSOC (see Appendix. \ref{App-Exact} for details). In Fig.~\ref{fig3}, we calculate the same results of Fig.~\ref{fig2} for the $\alpha_R=10$~meV\,nm using exact diagonalization, and in addition we show the dependence of the ground doublet on $\alpha_R$. Before explaining the detailed results of each panel, it is important to notice two symmetry facts on panels of Fig.~\ref{fig3}(a)-(b). First, the rotation $C_{2z}$ remains a symmetry for any $\alpha_R$. The state $\ket{n,m,\sigma}$ has eigenvalue $-i(-1)^{n+m}\sigma$, so the two members of every doublet belong to opposite sectors and may cross, while levels of the same sector repel. Second, the degeneracy of all levels at $\beta=45^\circ$, and of the ground doublet of a circular dot, is enforced by symmetry and survives unchanged. For the circular dot this symmetry is $C_{4z}\mathcal{T}$. At $\beta=45^\circ$ the ellipse still breaks $C_{4z}\mathcal{T}$, and the degeneracy is instead protected by the two mirror planes containing the dot axes which, with $C_{2z}$, form the group $C_{2v}$, whose double group has only a two-dimensional spinor representation. Panels (c) and (d) follow the $(0,0)$ doublet of the elliptical dot used in panel (b) from $\alpha_R=0$ to $20$~meV\,nm. Levels of the same sector cannot cross, so the lowest level of each $C_{2z}$ sector remains the continuation of $\ket{0,0,\uparrow}$ or $\ket{0,0,\downarrow}$ for every $\alpha_R$, and the two members are uniquely defined. As function of $\alpha_{R}$ both member of the ground state doublet move down with its spin state almost \emph{pure}. However, there will be admixture induced by RSOC with the first excited doublet, as shown in Fig. \ref{fig3}(d).
\begin{figure}[!htb]
\centering
\includegraphics[width=\linewidth]{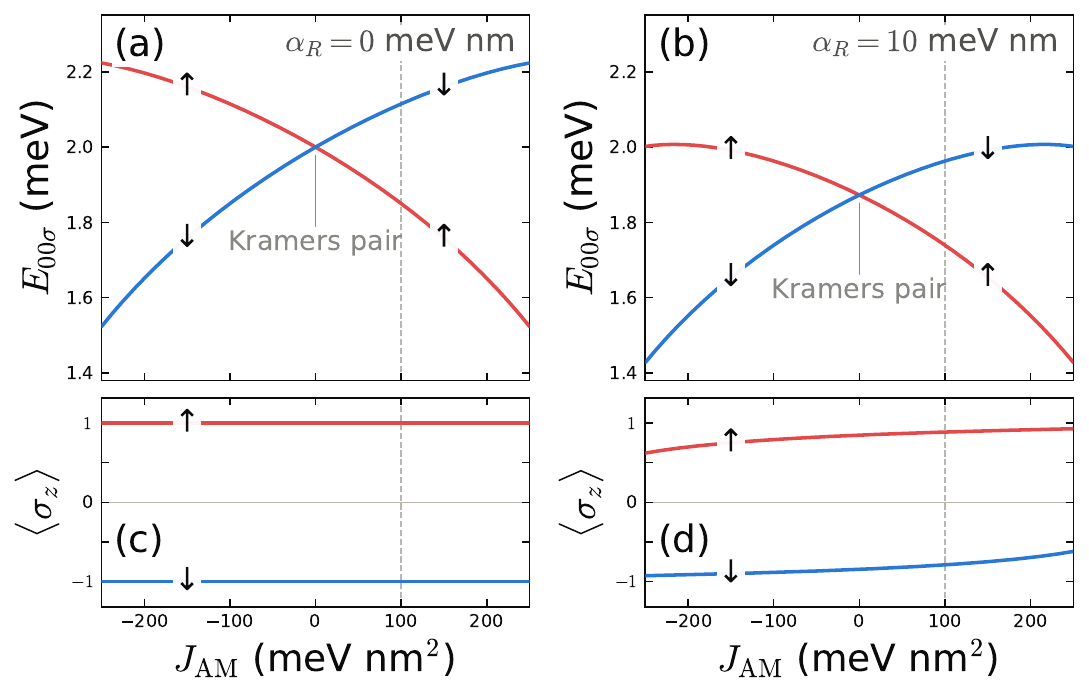}
\caption{The ground-state $E_{00\sigma}$ doublet versus the altermagnetic coupling $\JAM$, for $\hbar\omega_x=1$~meV, $r=3$ and $\beta=0$, from exact diagonalization. The range $|\JAM|\le250$~meV\,nm$^2$ corresponds to $|\zeta|\le0.66$. (a)~$\aR=0$; (b)~$\aR=10$~meV\,nm. The spin expectation value $\avg{\sigma_z}$ of each respective panel (a)-(b) are in the lower panels (c)-(d). At $\JAM=0$ the two states form a Kramers pair.}
\label{fig4}
\end{figure}

Now we turn our attention on the role of the altermagnet. For this purpose, we follow how the ground state doublet modifies as $\JAM$ is varied, for $\aR=0$~meV\,nm and with $\aR=10$~meV\,nm. For $\JAM=0$ the Hamiltonian is time-reversal invariant, so the two states are degenerate for any $\aR$, as required by Kramers theorem. Time reversal maps $\JAM\to-\JAM$, interchanges the two $C_{2z}$ sectors and reverses $\sigma_z$. Hence $E_\uparrow(\JAM)=E_\downarrow(-\JAM)$ and $\avg{\sigma_z}_\uparrow(\JAM)=-\avg{\sigma_z}_\downarrow(-\JAM)$. The splitting is therefore odd in $\JAM$, and the sign of $\JAM$ decides which spin is the ground state: $\uparrow$ for $\JAM>0$ and $\downarrow$ for $\JAM<0$, depending on this orientation of the elliptic dot. At $\JAM=0$ with $\aR\neq 0$, the two members are the two $C_{2z}$ eigenstates of the Kramers pair, and their polarizations are equal and opposite. Without RSOC, Fig.~\ref{fig4}(a), the two members are pure spin states (see Fig.~\ref{fig4}(c)) and the energies follow,  $E_{00\sigma}=\tfrac12\big[\hbar\omega_x\sqrt{1+\sigma\zeta}+\hbar\omega_y\sqrt{1-\sigma\zeta}\big]$, so the splitting is linear at small $\JAM$ and grows slightly faster at larger $|\JAM|$. For the case of $\aR\neq$0, Fig.~\ref{fig4}(b), the results are qualitatively similar. The Kramers point moves down, close to the spin-independent shift $-\Eso=-0.131$~meV. Moreover, for this specific set of parameters, the splitting is slightly reduced at the same values of $\JAM$. Interesting to mention is that the altermagnet alone creates the splitting -- Rashba coupling only reduces it. At $\JAM=0$ both members have $|\avg{\sigma_z}|=0.85$ (Fig.~\ref{fig4} (d)). As $|\JAM|$ grows, the ground member becomes more polarized ($0.89$ at $\JAM=100$ and $0.93$ at $\JAM=250$~meV\,nm$^2$), while the upper energy doublet becomes less polarized ($0.79$ and $0.62$). The ground member's Rashba partners, which have the opposite spin, are pushed further away by the altermagnet, whereas the excited doublet's counterpart come closer.

From the figures above we can notice that we can find a set of parameters, considering the interplay of $\JAM$ and $\aR$ that we can achieve a maximum value of splitting and maximize the spin polarization. 


\subsection{Spin Relaxation transition rates}
%
Knowing the specific form of the electron-phonon interaction Hamiltonian (see App.~\ref{App-HEPC}), we may proceed to calculate the transition rates from $\ket e\to\ket g$ between the two levels of the ground state doublet \cite{gsdoublet}, i.e. with the upper level $\ket e$, at $E_1=E_0+\Ds$, decays to the lower level $\ket g$, at $E_0$, and the energy $\Ds$ (the spin-split energy doublet with $J_{AM}$ and $\alpha_{R}$) is carried away by one acoustic phonon. At T = 0 no thermal phonons are present. The excited level therefore decays only by spontaneous phonon emission, and the reverse process, absorption, cannot occur~\cite{TnotZero}. By means of the Fermi's golden rule, we obtain \cite{PhysRevB.82.125401,PhysRevB.87.205432}
\begin{equation}
\Gamma_0=\frac{2\pi}{\hbar}\sum_{\bm q\lambda}\frac{\hbar}{2\rho A\omega_{\bm q\lambda}}\,q^2\,\big|F_\lambda(\bm q)\big|^2\,\delta(\Ds-\hbar\omega_{\bm q\lambda}),
\label{eq:golden}
\end{equation}
where $F_\lambda(\bm q)=\bra g M_\lambda(\varphi)\,e^{i\bm q\cdot\bm r}\ket e$, here $\lambda$ is associated to the different branches: LA is the longitudinal acoustic and TA is the transversal acoustic modes. The summation in $q$ is then replaced by the continuum form, $\sum_{\bm q}\to A\int q\,dq\,d\varphi/(2\pi)^2$, with the radial integral resulting into $q_\lambda=\Ds/\hbar v_\lambda$, where the area cancels out, and the integral would depend only on $\varphi$,
\begin{equation}
\Gamma_0=\frac{1}{4\pi\hbar}\sum_{\lambda=\text{LA,TA}}\int_0^{2\pi}d\varphi\;\frac{q_\lambda^2}{\rho v_\lambda^2}\;\big|F_\lambda\big(q_\lambda,\varphi\big)\big|^2 .
\label{eq:rate}
\end{equation}
For anisotropic elasticity, $v_\lambda$ and $q_\lambda$ depend on $\varphi$ and stay inside the integral. Equation~\eqref{eq:rate} is the zero-temperature rate, similar as the case treated in Ref.~\cite{PhysRevB.82.125401}. 
%

%

The matrix element $F_\lambda=\bra gM_\lambda e^{i\bm q\cdot\bm r}\ket e$ on the energy shell, $|\bm q|=q_\lambda$, have to be calculated for every phonon direction $\varphi$ in the evaluation of the transition rates in Eq.~\eqref{eq:rate}. From the exact diagonalization, $\ket g$ and $\ket e$ is obtained as spinors in the product basis $\ket {g(e)}=\sum_{n_X,n_Y,\sigma}c^{g (e)}_{n_Xn_Y\sigma}\,\ket{n_X}\ket{n_Y}\ket\sigma$, or $\ket {g(e)\sigma}=\sum_{n_X,n_Y}c^{g (e)\sigma}_{n_Xn_Y\sigma}\,\ket{n_X}\ket{n_Y}$ separating the spin part. The vertex $M_\lambda=\XiD P^+_\lambda+\XiA P^-_\lambda\sigma_z$ of Eq.~\eqref{eq:Hepq} (in App.~\ref{App-HEPC}) is diagonal in spin. We can then write,
\begin{equation}
F_\lambda=\XiD P^+_\lambda\,(G_\uparrow+G_\downarrow)+\XiA P^-_\lambda\,(G_\uparrow-G_\downarrow),
\label{eq:F}
\end{equation}
where $G_\sigma=\bra{g_\sigma}e^{i\bm q\cdot\bm r}\ket{e_\sigma}$. In Eq.~\ref{eq:F}, we can notice that the deformation potential \emph{probes} the sum $G_\uparrow+G_\downarrow$ (the charge form factor of the transition), while the bond-length term probes the difference $G_\uparrow-G_\downarrow$ (its spin $\sigma_z$ form factor). Since $\ket g$ and $\ket e$ have opposite majority spins, each $G_\sigma$ connects the majority component of one state with the Rashba-admixed minority component of the other through first excited doublet \cite{gsdoublet}. In the dot frame, $q_X=q\cos(\varphi-\beta)$ and $q_Y=q\sin(\varphi-\beta)$, and the plane wave factorizes, $e^{i\bm q\cdot\bm r}=e^{iq_XX}e^{iq_YY}$. With $X=\ell_x(b+b^\dagger)/\sqrt2$, the operator $e^{i\kappa X}=\exp[i\kappa\ell_x(b+b^\dagger)/\sqrt2]$ is a displacement operator. Its matrix elements are~\cite{PhysRev.177.1857}
\begin{equation}
\bra{m}e^{i\kappa X}\ket{n}=\sqrt{\frac{n_<!}{n_>!}}\,\Big(\frac{i\kappa\ell}{\sqrt2}\Big)^{|m-n|}e^{-\kappa^2\ell^2/4}\,L_{n_<}^{(|m-n|)}\Big(\frac{\kappa^2\ell^2}{2}\Big),
\label{eq:disp}
\end{equation}
with $\ell=\ell_x$, and analogously for $Y$ with $\ell_y$. Here $n_<=\min(m,n)$, $n_>=\max(m,n)$, and $L_n^{(k)}$ are generalized Laguerre polynomials. Using the expansions of $\ket{g_\sigma}$ and $\ket{e_\sigma}$ into $G_\sigma=\bra{g_\sigma}e^{i\bm q\cdot\bm r}\ket{e_\sigma}$, we obtain
\begin{equation}
G_\sigma=\sum_{n_X',n_Y'}\sum_{n_X,n_Y}c^{g*}_{n_X'n_Y'\sigma}\,c^{e}_{n_Xn_Y\sigma}f(n_X',n_Y',n_X,n_Y),
\end{equation}
with $f(n_X',n'_Y,n_X,n_Y)$=$\bra{n_X'}\bra{n_Y'}\,e^{iq_XX}e^{iq_YY}\,\ket{n_X}\ket{n_Y}$.
\\

\section{Results} 
\label{results}
As far as we are aware, the specific parameter values are so far not well described in the literature, requiring further investigation. However, we can assume an estimate from already reported values and from lattice considerations. For the minimal model implemented here, one needs a lattice constant $a$, which fixes $t$, the bond parameter $\beta_G$, and the mass density $\rho$ and sound velocities of the layer $v_{L,T}$. Our numerical results at $T$=0 (for $1/T_1\equiv\Gamma_0$) relies on the parameters listed in Table~\ref{params_relax} (unless otherwise stated) while sweeping the values: confinement length, Rashba SOC, dot orientation and altermagnet exchange field.
\begin{table}[!htb]
\centering
\begin{tabular}{@{}lll@{}}
\toprule
\textbf{Parameter} & \textbf{Value}\\
\midrule
$m^*$, $\JAM$, $\zeta$ & $0.1\,m_0$, $100$~meV\,nm$^2$, $0.2625$ \\
$\aR$ & $10$~meV\,nm\\
$a$ & $0.408$~nm \\
$t=\hbar^2/2m^*a^2$, $\delta=\JAM/a^2$ & $2.29$~eV, $0.60$~eV \\
$\beta_G=-d\ln t/d\ln d$ & $2$\cite{Harrison1980} \\
$\XiD=2\beta_Gt$ & $9.16$~eV \\
$\XiA=\zeta\XiD$ & $2.40$~eV \\
$\rho=M\cdot u/a^2$ & $3.24\times10^{-6}$~kg\,m$^{-2}$ \\
$C_{11}$, $C_{66}$ ($C_{12}=C_{11}-2C_{66}$) & $114.2$, $36.9$~N/m \\
$v_L$, $v_T$ & $5940$, $3375$~m/s \\
\bottomrule
\end{tabular}
\caption{Parameters of the minimal model used in the numerical results. We have assumed the lattice values commonly used in the V$_2X_2$O family: $a$ and the stiffnesses $C_{11}$, $C_{66}$ of monolayer V$_2$SeTeO~\cite{10.1021/acs.nanolett.3c04330}, and $\rho$ from its formula mass ($324.45$~u per cell). The couplings follow from Eq.~\eqref{eq:XiAM}, while $\rho v_L^2=C_{11}$, $\rho v_T^2=C_{66}$. Notice that we are using these values as representative, and the layer is treated as elastic and isotropic.
\label{params_relax}
}
\end{table}

\begin{figure}[!htb]
\centering
\includegraphics[width=\linewidth]{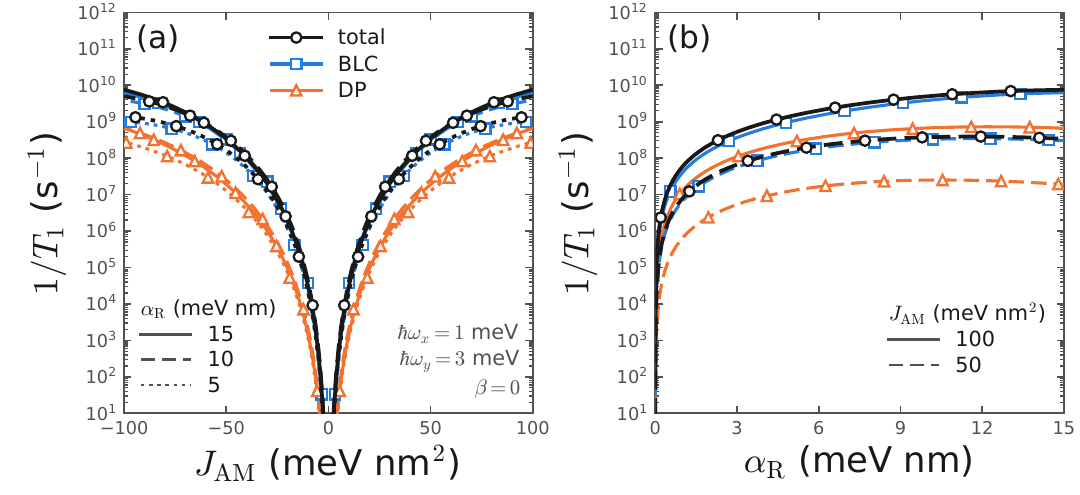}
\caption{Relaxation rate $1/T_1$ of the qubit doublet in the minimal model, for $\hbar\omega_x =
1 meV, \hbar\omega_y$ = 3 meV and $\beta$ = 0. Open black circles: both couplings (total). Open blue squares: bond-length coupling only (BLC). Orange with open triangles: deformation potential only (DP). Panel (a) is the rate versus the altermagnetic coupling $J_{AM}$, for $\alpha_R$ = 15 (solid lines), 10	(dashed) and 5 meV nm (dotted). All rates are even in $J_{AM}$ and vanish at $J_{AM}$ = 0. Panel (b) is the rate versus the Rashba coupling $\alpha_R$, for $J_{AM}$ = 100 (solid) and 50 meV 	nm$^2$ (dashed); towards $\alpha_R$ = 0 all rates vanish. Also, for $J_{AM}$ = 0 the ground state doublet is a Kramers pair and all rates vanish identically.}
\label{fig-relax1}
\end{figure}

In Fig.~\ref{fig-relax1} we show how the rates change with $J_{AM}$ and $\alpha_{R}$, while the ratio $r$=3 (elongated along $X$, with $\hbar\omega_x$=1.0 meV) and $\beta$=0 is fixed. In Fig.~\ref{fig-relax1} (a) the curves of $1/T_{1}$ for different channels: BLC (blue open squares line), DP (orange open triangles line) and total contribution (black open circle line) is plotted as function of $J_{AM}$. For values of $\vert J_{AM}\vert \rightarrow$0, all the rates curve goes to zero, in fact, for $J_{AM}$=0, time reversal makes the ground state doublet $\ket{g}$ and $\ket{e}$ a Kramers pair, so $\Delta_{s}$=0 and no phonon can be emitted. Also, it is possible to observe that time reversal maps the dot with $J_{AM}$ onto the dot with -$J_{AM}$ (reversal of the N\'eel vector). It also reverses the sign of $\XiA$, since $\sigma_z$ is odd, and in the minimal model -$\XiA$ is exactly the coupling that belongs to -$J_{AM}$. As an anti-unitary symmetry, it preserves the moduli of all matrix elements, so all rates are even in $J_{AM}$. 
For small values of $\vert J_{AM}\vert$, both spin relaxation channels grows exponentially. For instance,
at small $|J_{AM}|$ ($\lesssim20$ meV\,nm$^2$ here) both channels follow $1/T_1\propto J_{AM}^6$. 
For higher values of $\vert J_{AM}\vert$, there is a slowing down in the growth, as the doubled energy splitting enhances making the emitted phonons \emph{shorter}. As phonons shorter than the dot are emitted inefficiently, we expect a lowering in the relaxation rates. Also, it is important to notice that Rashba coupling, which enables the spin flip ($\propto\alpha_{R}^2$) and the spin mixing of the doublet quenches the spin splitting. From the curves, we can notice that the rate is therefore non monotonic in $\alpha_R$ at fixed $J_{AM}$. Furthermore, the two couplings (DP and BLC) interfere constructively in the rates [see Eq.~(\ref{eq:F})], so the total rate exceeds the sum (DP + BLC). In Fig.~\ref{fig-relax1} (b) we show how the rates vary as function of $\alpha_R$, for different values of $J_{AM}$. As expected, for $J_{AM}$=0, the Kramers pair results in zero rate values regardless of $\alpha_{R}$ parameter, therefore, we only show the curves for $J_{AM}\neq$0. For $\alpha_{R}$=0, the $\sigma_{z}$ is conserved, hence, all channels of the spin relaxation vanish identically to zero. As $\alpha_R$ is switched on, the rates grow as $\alpha_R^2$ and then reach a maximum, which for the total rate at $J_{AM}=100$ meV\,nm$^2$ lies at $\alpha_R\simeq16$ meV\,nm, just beyond the plotted range. Because of the interplay between the $J_{AM}$ and $\alpha_{R}$ on the spin splitting, for higher value of $\alpha_{R}$, $\Delta_{s}$ is reduced reflecting in the lowering of the rates. For the default parameters ($r=3$, $\beta=0$, $J_{AM}=100$ meV\,nm$^2$, $\alpha_R=10$ meV\,nm) we find $\Delta_s\simeq0.22$ meV and a phonon-limited $T_1\simeq0.2$ ns at $T=0$, i.e., $\Delta_sT_1/\hbar\simeq70$. Reducing $\alpha_R$ to $2$ meV\,nm increases this ratio to about $1700$ while slightly increasing $\Delta_s$, because $1/T_1\propto\alpha_R^2$ at weak Rashba coupling.

\begin{figure}[!htb]
\centering
\includegraphics[width=\linewidth]{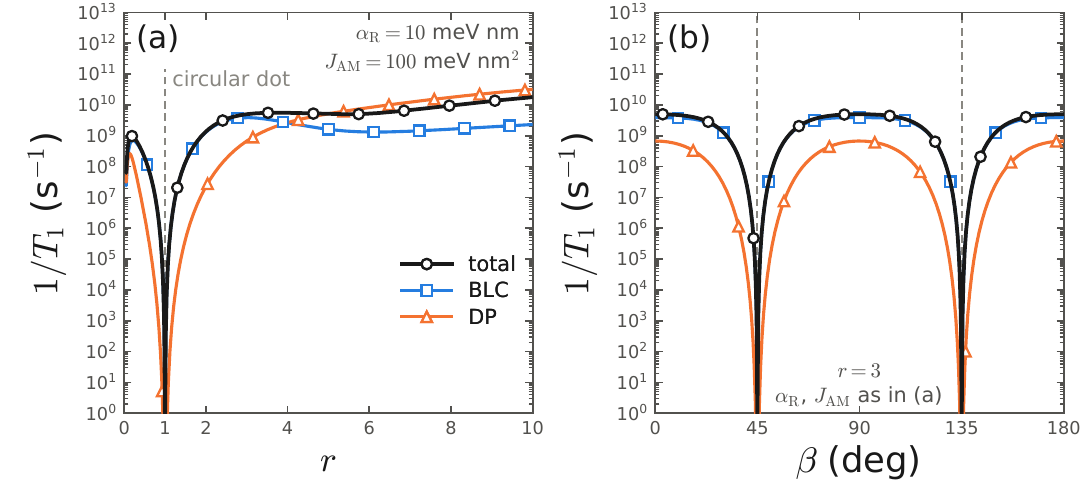}
\caption{Relaxation rate $1/T_{1}$ in the minimal model, for $\alpha_R$ = 10 meV nm, $J_{AM}$ =
100 meV nm$^2$ and $\hbar\omega_x$ = 1 meV. Black with open circles (total), blue with open squares (BLC) and orange with open triangles (DP). (a) Rate versus the aspect ratio $r$ from 0.05 to 10, for $\beta$ = 0. The dashed line in (a) marks the circular dot, where the rates vanish due to symmetry. (b) Rate versus the dot orientation $\beta$ at $r$ = 3. The rates 
vanish at $\beta$ = 45$^\circ$ and 135$^\circ$ (dashed lines), are symmetric about these angles and repeat, by symmetry, every 90$^\circ$.}
\label{fig-relax2}
\end{figure}

Figure~\ref{fig-relax2} shows how the rate varies with $r$, i.e. the ratio of the spatial confinement lengths. A similar trend is observed in the vicinity of $r$=0.0 for both BLC and DP channels, with the BLC channel dominating. At $r\rightarrow 1$ (circular dot), the spin splitting ground state doublet $\Delta_{s} \propto \vert r-1\vert$, hence the rates vanish symmetrically for $r<$1 and $r>$1. Near $r=1$, and likewise near $\beta=45^\circ$, the rates scale as $\Delta_s^4$ (BLC) and $\Delta_s^6$ (DP). For this specific values of $J_{AM}$ and $\alpha_R$, a crossover is observed at $r$=4.0 marking the point where beyond it the DP channel dominates, and the interference in the LA branch becomes destructive. In Fig.~\ref{fig-relax2} (b) we show how the rates as function of the dot orientation $\beta$. As expected from the $d-$wave symmetry argument, the rates would symmetrically vanish about $\beta$=45$^{\circ}+n\pi/2$ ($n=0,1,2,\ldots$). For all $\beta$, the BLC rate dominates over the DP, with the cost of $\Delta_{s}\approx \Delta_s(0)\cos(2\beta)$. Therefore, the orientation is an efficient tuning mechanism on the $1/T_1$ rate. Tuning the dot towards the degeneracy points also increases $\Delta_sT_1/\hbar$, but at the cost of a smaller splitting and hence a lower working temperature.
\begin{figure}[!htb]
\centering
\includegraphics[width=\linewidth]{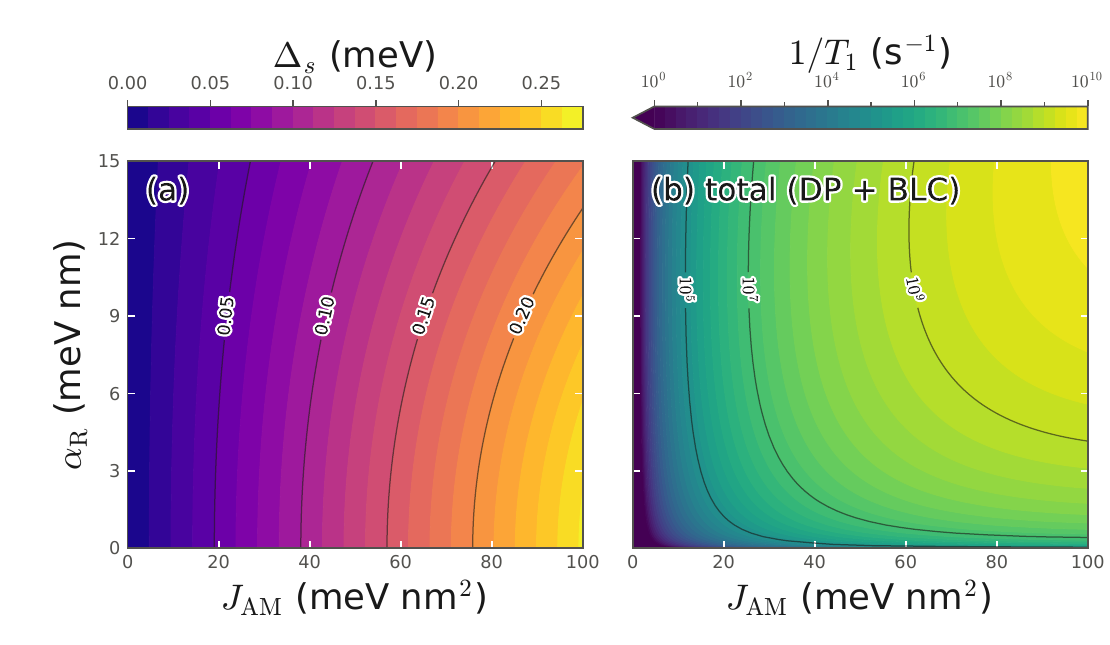}
\caption{Splitting ($\Delta_{s}$) and total relaxation rate (DP + BLC) over the plane of the altermagnetic coupling 	$J_{AM}\ge$ 0 and the Rashba coupling $\alpha_R$, for the default dot: $r$=3.0 ($\hbar\omega_x$ = 1 meV, $\hbar\omega_y$ = 3 meV) and
$\beta$= 0. (a) Splitting $\Delta_{s}$ of the ground state qubit doublet, with contour lines. (b) Total rate, with both couplings 	(deformation potential and bond-length coupling), on a logarithmic color scale with contour lines; the rate vanishes on the lines $J_{AM}$= 0 	and $\alpha_{R}$ = 0. Both quantities are even in $J_{AM}$, so the maps for $J_{AM}<$ 0 are the mirror images of these.}
\label{fig-relax3}
\end{figure}

A contour map of the spin energy splitting ($\Delta_{s}$) and the total spin relaxation rate (DP + BLC) as function of $\alpha_{R}$ and $J_{AM}$ is shown in Fig.~\ref{fig-relax3}, for fixed value of $\beta$=0 and $r$=3.0 ($\hbar\omega_x$ = 1 meV and $\hbar\omega_y$ = 3 meV) within the  minimal model. Figure.~\ref{fig-relax3} (a) $\Delta_{s}$ grows almost linearly with $J_{AM}$, recasting Eq.~(\ref{eq:Delta0}) through $\Delta_0 \propto \zeta$, and decreases with $\alpha_{R}$ by the Rashba quench: the contour lines bend in a non-linear shape towards larger $J_{AM}$ as $\alpha_R$ grows, this explains the asymmetries observed in Fig.~\ref{fig-relax1}. The quench is nearly the same fraction at every $J_{AM}$. At $J_{AM}$ = 0 the splitting is exactly zero for every $\alpha_{R}$ (Kramers pair). In Fig.~\ref{fig-relax3}(b) we see that the total rate vanishes along both axes and grows towards large $J_{AM}$ and large $\alpha_R$. The total rate dependence shows to be of stronger power behavior for $J_{AM}$ compared to $\alpha_{R}$, however, at fixed $J_{AM}$ every rate has a maximum in $\alpha_{R}$, where the growth $\alpha_{R}$ is compensated by the Rashba quench of $\Delta_{s}$. The maximum moves to larger $\alpha_{R}$ as $J_{AM}$ grows. This is why the contour lines of panel Fig.~\ref{fig-relax3}(b) turn back towards smaller $J_{AM}$ at large $\alpha_R$.

\section{Final remarks}
\label{summary} 
In summary, we have studied the spin relaxation rates in an elliptical $d$-wave altermagnetic quantum dot. The quantum dot is confined by electric gate fields forming a parabolic potential. By appropriately tuning the electric fields along the $x$- and $y$-axes, the broken spatial symmetry, dot orientation, and broken time-reversal symmetry induced by the altermagnetic field allow for all-electrical tunability of the rates. We evaluated these rates by performing exact numerical diagonalization of the Hamiltonian and subsequently using the resulting eigenvalues and eigenstates in Fermi's golden rule. For representative parameters we obtain $T_1\simeq0.2$ ns at $\Delta_s\simeq0.22$ meV. Lowering $\alpha_R$ increases $T_1$ without reducing the splitting, whereas tuning the shape towards the circular dot increases $T_1$ at the expense of $\Delta_s$.
Our results differ qualitatively from those for previously studied materials. In GaAs and other III--V quantum dots, the spin doublet is a Kramers pair at $B=0$; an external magnetic field breaks time reversal and splits it by $g\mu_B B$. Because the phonon potential is even under time reversal, its spin--orbit-admixed matrix element between Kramers partners vanishes at $B=0$ (the Van Vleck cancellation) and is restored only in proportion to $g\mu_B B$~\cite{Khaetskii2001,Golovach2004}. In a graphene dot without valley mixing, both qubit states lie in the same valley and do not form a Kramers pair. The cancellation is therefore absent for both the DP and the BLC couplings, and the rates depend much more weakly on the field, as $B^4$ (DP) and $B^2$ (BLC) \cite{PhysRevB.82.125401}. In the elliptic altermagnetic quantum dot, no external field is needed: the altermagnetic term $J_{\rm AM}(k_x^2-k_y^2)\sigma_z$ breaks time reversal and, like the Zeeman field in GaAs, splits the doublet for every dot orientation except $\beta=45^\circ$ and $135^\circ$.
The deformation potential is suppressed for a different reason. For $J_{AM}\neq0$ time reversal is broken, so the doublet is not a Kramers pair even where it is degenerate. For parabolic confinement, however, $[H,k_X]=im^*\omega_x^2X$ holds exactly for any $J_{AM}$ and $\alpha_R$, which gives $
\langle g|X|e\rangle=\frac{i\Delta_s}{m^*\omega_x^2}\,\langle g|k_X|e\rangle$,
and similarly for $Y$. The leading DP matrix element therefore vanishes with $\Delta_s$. The operators $X\sigma_z$ and $Y\sigma_z$ entering the bond-length coupling obey no such constraint, so the BLC channel dominates as the degeneracy is approached through the dot shape or orientation. This suppression is specific to parabolic confinement. Anharmonic terms allow a finite DP dipole element at degeneracy when $J_{AM}\neq0$, so that the DP rate crosses over from higher to lower order in $\Delta_s$.


\begin{acknowledgments}
G.S.D. thanks the computer support from LaMCAD/UFG. EV thanks support from CNPq (Process
301714/2025-8). AI (Anthropic Claude Opus 5.5 and 5.6) was interactively used 
to assist in the numerical coding and in the figures scripts, with extensive checking by the authors for correctness. The authors remain responsible for all calculations performed.
\end{acknowledgments}

\section*{Data Availability}
The numerical data supporting this article are not publicly accessible, but can be made available upon reasonable request.	

\appendix
\renewcommand{\thefigure}{A.\arabic{figure}}
\setcounter{figure}{0}

\section{Parameter scales and constants}
\label{App-A}
The parameter scales, including the spin--orbit length $\ell_{so}$~\cite{PhysRevLett.87.256801,PhysRevLett.110.016805}, are listed in Table~\ref{tab:params}. We also use the following identity throughout, $\frac{\ell_i^2}{\ell_{so}^2}=\frac{E_{so}}{\hbar\omega_i}$.
\begin{table}[h]
\centering
\caption{Parameter scales of the problem, which will later define the values for the numerical calculations, considering the constrain $|\zeta|<1$.}
\label{tab:params}
\begin{tabular}{@{}lll@{}}
\toprule
Quantity & Definition \\
\midrule
effective mass & $m^*$\\
confinement energies & $\hbar\omega_x,\ \hbar\omega_y$\\
Rashba coupling & $\alpha_R$\\
altermagnetic coupling & $J_{AM}$\\
dot orientation & $\beta$\\
\midrule
altermagnetic anisotropy & $\zeta=2m^*J_{AM}/\hbar^2$\\
confinement lengths & $\ell_{x,y}=\sqrt{\hbar/m^*\omega_{x,y}}$\\
spin--orbit length & $\ell_{so}=\hbar^2/m^*\alpha_R$\\
spin--orbit energy & $E_{so}=m^*\alpha_R^2/\hbar^2$\\
\bottomrule
\end{tabular}
\end{table}

\section{Exact solution for $\alpha_R$=0}
\label{App-B}
For $\alpha_R=0$, $\sigma_z$ is a conserved quantity. With the aid of the mass anisotropy in Eq.~(\ref{Hdot}), with $\bm{d}(\bm{k}) = \Big(0,0,J_{\text{AM}} (k_x^2 - k_y^2) \Big)$, each spin sector is a two-dimensional harmonic oscillator~\cite{Sakurai2011} with spin-dependent anisotropic mass and the specific case of $\beta$=0, we get
\begin{equation}
H_\sigma=\frac{\hbar^2k_x^2}{2m_{x\sigma}}+\frac{\hbar^2k_y^2}{2m_{y\sigma}}+\tfrac12m^*(\omega_x^2x^2+\omega_y^2y^2),
\end{equation}
where $\sigma=\pm1$ is the spin projection along $z$ ($\sigma=+1\equiv{\uparrow}$, $\sigma=-1\equiv{\downarrow}$) and $m_{x\sigma}$, $m_{y\sigma}$ are the spin-dependent masses ($m_{x\sigma}=m^*/(1+\sigma\zeta)$ and $m_{y\sigma}=m^*/(1-\sigma\zeta)$). The eigenstates $\ket{nm\sigma}$ are products of one-dimensional oscillator eigenstates with $n=0,1,2,\dots$ quanta along $x$ and $m=0,1,2,\dots$ quanta along $y$, times the spin state $\ket{\sigma}$. The eigenvalues are given by
\begin{equation}
E_{nm\sigma}=\hbar\omega_x\sqrt{1+\sigma\zeta}\,\big(n+\tfrac12\big)+\hbar\omega_y\sqrt{1-\sigma\zeta}\,\big(m+\tfrac12\big),
\label{eq:exact}
\end{equation}
with spin-dependent oscillator lengths $\ell_{x\sigma}=\ell_x(1+\sigma\zeta)^{1/4}$ and $\ell_{y\sigma}=\ell_y(1-\sigma\zeta)^{1/4}$, with $\zeta$ given in Table~\ref{tab:params}. For a general (n,m) doublet, the splitting is given by,
\begin{equation}
E_{nm\downarrow}-E_{nm\uparrow}=f(\zeta)\big[\hbar\omega_y(m+\tfrac12)-\hbar\omega_x(n+\tfrac12)\big].
\label{eq:nmsplit}
\end{equation}
Notice that it vanishes when $\omega_y/\omega_x=(2n+1)/(2m+1)$. For instance, the $(1,0)$ doublet: the pair $\ket{10\uparrow}$, $\ket{10\downarrow}$ with one quantum along the soft axis $x$ and none along $y$. It is accidentally degenerate at $\omega_y=3\omega_x$, because $\hbar\omega_y(0+\tfrac12)=\hbar\omega_x(1+\tfrac12)$. The extra kinetic energy along $x$ exactly compensates the zero-point imbalance that splits the ground doublet. This accidental degeneracy is lifted by $\alpha_R$. For the orbital ground doublet the splitting is
\begin{eqnarray}
E_{00\downarrow}-E_{00\uparrow}=\tfrac12\big(\hbar\omega_y-\hbar\omega_x\big)\,f(\zeta),
\label{eq:Delta0}
\end{eqnarray}
with $f(\zeta)=\sqrt{1+\zeta}-\sqrt{1-\zeta}\,=\zeta+\frac{\zeta^3}{8}+\dots$ \cite{abadillo}. The ground state doublet can be generalized for an arbitrary rotation angle $\beta$, to leading order in $\zeta$, by multiplying Eq.~\ref{eq:Delta0} by $\cos(2\beta)$. This becomes clear why the ground state doublet becomes zero for $\beta$=$\pi/4$ and $\beta$=$3\pi/4$ in both panels of Fig.~\ref{fig2}(b) and Fig.~\ref{fig3}(b), independently if $\alpha_{R}\neq$0.

\section{Oscillator-basis: exact diagonalization}
\label{App-Exact}
The gate confined quantum-dot Hamiltonian, described in Eq.~(\ref{Hdot}) with $V=\tfrac12m^*(\omega_x^2X^2+\omega_y^2Y^2)$, has no analytical (closed-form) solution, when we consider $\JAM$ and $\aR$ non-zero. Therefore, we have numerically evaluated the lowest eigenvalues and eigenvectors of the full problem by means of exact diagonalization. For simplicity, we have considered a truncated basis of two-dimensional harmonic-oscillator states $\ket{n_X,n_Y,\sigma}$, along the principal axes of the dot. We will define the basis along the principal axes of the confinement, so we rewrite Eq.~\eqref{Hdot} in the dot frame. With $k_X$ and $k_Y$ the momenta along $X$ and $Y$,
\begin{equation}
k_x=\cos\beta\,k_X-\sin\beta\,k_Y,\qquad k_y=\sin\beta\,k_X+\cos\beta\,k_Y,
\end{equation}
and therefore
\begin{equation}
k_x^2-k_y^2=\cos2\beta\,(k_X^2-k_Y^2)-2\sin2\beta\,k_Xk_Y .
\end{equation}
The Hamiltonian in the dot frame is
%

\begin{eqnarray}
H_{dot}^{\prime}&=&ta^2(k_X^2+k_Y^2)+\tfrac12m^*(\omega_x^2X^2+\omega_y^2Y^2)\nonumber \\
                &&+\JAM\big[\cos2\beta (k_X^2-k_Y^2)-2\sin2\beta k_Xk_Y\big]\sigma_z\nonumber \\
                &&+\aR\big[(\sin\beta k_X+\cos\beta k_Y)\,\sigma_x-(\cos\beta k_X\nonumber \\
                && -\sin\beta k_Y)\,\sigma_y\big],
\label{Hdotnew} 
\end{eqnarray}

with $ta^{2}=\frac{\hbar^2}{2m^{*}}$. We can rewrite the above Hamiltonian in the second quantization form exploring the quantum harmonic oscillator form, by assuming $b_{X(Y)}$($b_{X(Y)}^\dagger$) be the lowering (raising) operator, $[b_{X(Y)},b_{X(Y)}^\dagger]=1$:
\begin{eqnarray}
X(Y)&=&\frac{\ell}{\sqrt2}\,(b_{X(Y)}+b_{X(Y)}^\dagger),\\\nonumber
k_{X(Y)}&=&\frac{i}{\sqrt2\,\ell}\,(b_{X(Y)}^\dagger-b_{X(Y)}),\\\nonumber
k_{X(Y)}^2&=&\frac{1}{2\ell^2}\big(2b_{X(Y)}^\dagger b_{X(Y)}+1-b_{X(Y)}^{\dagger2}-b_{X(Y)}^2\big).
\label{ladder}
\end{eqnarray}
With the above ladder operators we find the Hamiltonian matrix and solve it by exact diagonalization. Notice that the eigenfunctions are the real Hermite functions $\langle X|n\rangle=\frac{1}{\sqrt\ell}\,\varphi_n\!\Big(\frac X\ell\Big)$, where $\varphi_n(\xi)=\frac{H_n(\xi)\,e^{-\xi^2/2}}{\sqrt{2^n\,n!\,\sqrt\pi}}$ \cite{Sakurai2011}.
\section{Electron-phonon Hamiltonian in the minimal model}
\label{App-HEPC}
\subsection{BLC contribution to the EPC}
\label{sec:tb}
In order to obtain the bond length change contribution to the electron-phonon Hamiltonian, we need to define the crystal lattice. The effective low energy Hamiltonian for the altermagnet [(Eq.~\ref{Hk})] can be obtained by using different real space minimal models for altermagnet~ \cite{PhysRevB.110.144412,PhysRevB.108.224421}. However, for simplicity, we have used an effective two-sublattice model for the altermagnetic Lieb lattice (SG 123), as described by Roig \emph{et al.}~\cite{PhysRevB.110.144412,PhysRevLett.134.096703}. To first order in the strain $u_{ij}=\tfrac12(\partial_iu_j+\partial_ju_i)$ and to zeroth order in $\bm k$, the band-edge Hamiltonian contains only those products of a strain component and a spin matrix that are invariant under the symmetry group~\cite{BirPikus1974,winkler2003spin}. For a collinear altermagnet without spin--orbit coupling, the relevant group is the spin group~\cite{PhysRevX.12.031042}. 

The in-plane strains transform as: $u_{xx}+u_{yy}$ ($A_{1g}$, invariant), $u_{xx}-u_{yy}$ ( $B_{1g}$, odd under $C_{4z}$ and $M_{xy}$), $u_{xy}$ ($B_{2g}$, odd under $C_{4z}$ but even under $M_{xy}$). Therefore, the invariant compositions are $(u_{xx}+u_{yy})\sigma_0$ and $(u_{xx}-u_{yy})\sigma_z$, and we may write the Hamiltonian,
\begin{equation}
H_{\text{ep}}=\XiD\,(u_{xx}+u_{yy})+\XiA\,(u_{xx}-u_{yy})\,\sigma_z.
\label{eq:Hep}
\end{equation}
From the above equation obtained by symmetry constraints, the parameters $\XiD$ and $\XiA$ are associated to the \emph{deformation potential} and the spin-dependent (piezomagnetic) channel, respectively, both produced by the strain. Notice that in the graphene literature the two terms of Eq.~(\ref{eq:Hep}) are usually named the \emph{deformation potential} and \emph{bond-length} term \cite{PhysRevB.82.125401}. In the minimal model, however, both coefficients come from the bond-length change: its isotropic part shifts the band edge ($\XiD$), and its anisotropic part splits the spins ($\XiA$). To find the specific form of these constants it is necessary to recast the minimum lattice model ~\cite{7q2d-jcqg,PhysRevB.110.144412,PhysRevB.108.184505,1063}. The first term in Eq.~(\ref{eq:Hep}) is spin independent a time-reversal invariant, with a usual deformation potential form~\cite{BirPikus1974}. The second term in Eq.~\ref{eq:Hep}  is odd under reversal of the Néel vector. Notice that as we have neglected the RSOC admixture, no spin-flip occurs at first order. To find the constants in Eq.~(\ref{eq:Hep}), we estimate for the Lieb lattice ~\cite{PhysRevB.110.144412,PhysRevB.111.184408,PhysRevLett.134.096703}. A bond along $i$ is stretched by $u_{ii}$, so that $t_i\to t_i(1-\beta_Gu_{ii})$, with $\beta_G=-d\ln t/d\ln d$, with $d$ standing for the interatomic bond length. Harrison's scaling $t\propto d^{-2}$ gives $\beta_G=2$~\cite{Harrison1980}. Inserting this into the bonds of the minimal model \cite{PhysRevB.110.144412,PhysRevB.111.184408,PhysRevLett.134.096703}, one can show that
\begin{equation}
\XiD=2\beta_Gt,\qquad \XiA=\frac{2\beta_G\JAM}{a^2}=\zeta\,\XiD.
\label{eq:XiAM}
\end{equation}
Both couplings come from the same bond modulation, so their ratio is fixed by the band parameter $\zeta$. 
%

\subsection{Acoustic phonons and the electron--phonon vertex}
Now we may express the strain of Eq.~\eqref{eq:Hep} through the phonon operators. Treating the layer as an elastically isotropic continuum, as for graphene~\cite{PhysRevB.65.235412,PhysRevB.82.125401}. Its in-plane acoustic modes are pure longitudinal (LA) and transverse (TA) waves~\cite{Landau1986}:
\begin{eqnarray}
\omega_{\bm q\lambda}&=&v_\lambda q,\\\nonumber
\bm e_{\text{LA}}&=&\hat{\bm q}=(\cos\varphi,\sin\varphi),\\\nonumber
\bm e_{\text{TA}}&=&\hat{\bm z}\times\hat{\bm q}=(-\sin\varphi,\cos\varphi),
\label{eq:modes}
\end{eqnarray}
where $\varphi$ is the angle of $\bm q$ to the $x$ axis. The velocities are given by $\rho v_L^2=C_{11}$ and $\rho v_T^2=C_{66}$, with $\rho$ the mass per unit area and $C_{11}$ and $C_{66}$ the two-dimensional stiffness. On an area $A$~\cite{PhysRevB.65.235412},
\begin{equation}
\bm u(\bm r)=\sum_{\bm q\lambda}\sqrt{\frac{\hbar}{2\rho A\omega_{\bm q\lambda}}}\;\bm e_\lambda(\bm q)\,\big(b_{\bm q\lambda}\,e^{i\bm q\cdot\bm r}+b^\dagger_{\bm q\lambda}\,e^{-i\bm q\cdot\bm r}\big).
\label{eq:u}
\end{equation}
The polarization vectors of Eq.~\eqref{eq:modes} are real and odd, $\bm e_\lambda(-\bm q)=-\bm e_\lambda(\bm q)$, and with real polarizations this form is Hermitian, as a displacement must be. The compact form $(b_{\bm q\lambda}+b^\dagger_{-\bm q\lambda})\,e^{i\bm q\cdot\bm r}$ is Hermitian only if $\bm e_\lambda(-\bm q)=\bm e_\lambda^*(\bm q)$. With the real, odd vectors of Eq.~\eqref{eq:modes} it would give $\bm u^\dagger=-\bm u$. Since $\partial_je^{\pm i\bm q\cdot\bm r}=\pm iq_je^{\pm i\bm q\cdot\bm r}$, each mode contributes $u_{ij}=\tfrac i2(q_ie_j+q_je_i)$ times its amplitude. The two combinations in Eq.~\eqref{eq:Hep} are
\begin{equation}
u_{xx}\pm u_{yy}=\sum_{\bm q\lambda}\sqrt{\frac{\hbar}{2\rho A\omega_{\bm q\lambda}}}\;iq\,P^{\pm}_\lambda(\varphi)\,\big(b_{\bm q\lambda}\,e^{i\bm q\cdot\bm r}-b^\dagger_{\bm q\lambda}\,e^{-i\bm q\cdot\bm r}\big),
\label{eq:strain}
\end{equation}
where $P^{\pm}_\lambda=\hat q_xe_{\lambda x}\pm\hat q_ye_{\lambda y}$, with the polarizations of Eq.~\eqref{eq:modes}, $P^\pm_{\text{LA}}=(1,\cos2\varphi)$ and $P^\pm_{\text{TA}}=(0,-\sin2\varphi)$. From these definitions, we can finally obtain,
\begin{equation}
H_{\text{ep}}=\sum_{\bm q\lambda}\sqrt{\frac{\hbar}{2\rho A\omega_{\bm q\lambda}}}\;iq\,M_\lambda(\varphi)\,\big(e^{i\bm q\cdot\bm r}\,b_{\bm q\lambda}-e^{-i\bm q\cdot\bm r}\,b^\dagger_{\bm q\lambda}\big),
\label{eq:Hepq}
\end{equation}
where $M_{\text{LA}}=\XiD+\XiA\cos2\varphi\,\sigma_z$, $M_{\text{TA}}=-\XiA\sin2\varphi\,\sigma_z$
Longitudinal phonons carry both couplings. Transverse phonons couple only through the bond-length term, which later will be shown to be dominant in the results. Also, note that the altermagnet is a scalar exchange field acting on the real spin. Only $B_{1g}$ strain
couples, so the vertex inherits the d-wave form factor of the band. LA phonons propagating
along the diagonals, and TA phonons propagating along the crystal axes, do not couple to
the spin.

\bibliographystyle{apsrev4-2} 
\bibliography{references}

\begin{thebibliography}{72}
\bibitem [{mas()}]{mass-anisotropy}%
  \BibitemOpen
  \href@noop {} {}\bibinfo {note} {A useful way to read the altermagnetic term
  is to combine it with $\epsilon_0$ for $\alpha_R=0$. For spin $\sigma=\pm1$
  along $z$, $\epsilon_0(\bm{k})+\sigma
  J_{AM}(k_x^2-k_y^2)=\frac{\hbar^2k_x^2}{2m_{x\sigma}}+\frac{\hbar^2k_y^2}{2m_{y\sigma}}$,
  $ m_{x\sigma}=\frac{m^*}{1+\sigma\zeta}$,
  $m_{y\sigma}=\frac{m^*}{1-\sigma\zeta}$, $
  \zeta\equiv\frac{2m^*J_{AM}}{\hbar^2}$. The two spin species have the
  \emph{same} anisotropic mass tensor rotated by $90^\circ$. For $J_{AM}>0$,
  spin~$\uparrow$ is \emph{light} along $x$ and \emph{heavy} along $y$, and
  spin~$\downarrow$ is the reverse. The model is bounded from below only if
  $|\zeta|<1$, which is a condition that must be satisfied.}\BibitemShut
  {Stop}%
\bibitem [{rat()}]{ratio}%
  \BibitemOpen
  \href@noop {} {}\bibinfo {note} {We might also define the useful ratio
  $\ell_y/\ell_x=\frac{1}{\sqrt{r}}$, with
  $r=\hbar\omega_y/\hbar\omega_x$.}\BibitemShut {Stop}%
\bibitem [{Tno()}]{TnotZero}%
  \BibitemOpen
  \href@noop {} {}\bibinfo {note} {We might also consider the finite
  temperature situation, where phonon modes of energy $\Ds$ are thermally
  occupied, with $n=[\exp(\Ds/k_BT)-1]^{-1}$. In this case, excited state may
  decay by spontaneous plus stimulated emission at the rate $\Gamma_0(n+1)$,
  and the ground partner is excited by absorption at the rate $\Gamma_0n$. The
  populations relax towards equilibrium at the sum of the two rates. For a
  one-phonon process between two spin levels results,
  $1/T_{1}=\Gamma_0\,(2n+1)=\Gamma_0\coth\frac{\Ds}{2k_BT}$~\cite{PhysRevLett.95.166603}.}\BibitemShut
  {Stop}%
\end{thebibliography}
\end{document}